\documentclass[11pt]{article}
\usepackage[margin=1in]{geometry}
\usepackage[T1]{fontenc}
\usepackage{lmodern,microtype,amsmath,amssymb,booktabs,array,graphicx,natbib}
\usepackage[colorlinks=true,allcolors=black]{hyperref}
\hypersetup{pdftitle={Profitability Persistence and Accounting Information in Chinese Firms},pdfauthor={Lilian Chien Jiang; William Guey; Ziyi Qiao; Vitor D. de Moura; Yushi Ma; Jos\'e O. Gomes},pdfkeywords={profitability persistence, firm performance, accounting information, China, L25, D22, G17, M41, C53}}
\usepackage{caption,float}
\renewcommand{\baselinestretch}{1.08}
\title{Profitability Persistence and\\Accounting Information in Chinese Firms}
\author{\parbox{\dimexpr\textwidth-2\tabcolsep\relax}{\centering
\normalsize Lilian Chien Jiang\textsuperscript{1}, William Guey\textsuperscript{2,*}, Ziyi Qiao\textsuperscript{3}\\[3pt]
Vitor D. de Moura\textsuperscript{4}, Yushi Ma\textsuperscript{5}, Jos\'e O. Gomes\textsuperscript{6}\\[8pt]
\footnotesize\textsuperscript{1}Santander Brasil\\
\textsuperscript{2}Department of Industrial Engineering, Tsinghua University, Beijing, China\\
\textsuperscript{3}School of Economics and Management, Tsinghua University, Beijing, China\\
\textsuperscript{4}School of Social Sciences, Tsinghua University, Beijing, China\\
\textsuperscript{5}Department of War Studies, King's College London, University of London,\\ London, United Kingdom\\
\textsuperscript{6}Department of Industrial Engineering, Federal University of Rio de Janeiro,\\ Rio de Janeiro, Brazil\\[5pt]
\textsuperscript{*}Corresponding author: \href{mailto:guijt24@mails.tsinghua.edu.cn}{guijt24@mails.tsinghua.edu.cn}
}}
\date{October 2026}
\begin{document}
\maketitle
\begin{abstract}
How persistent is firm profitability, and what do accounting ratios reveal beyond current performance? We study next-year return on equity (ROE) in two historical Chinese listed-company data snapshots. In the primary panel, with 15,258 observations for 2015--2019, positive ROE is substantially more persistent than negative ROE in least-absolute-deviations (LAD) forecasts. Allowing persistence to differ across these states reduces mean absolute forecast error by 0.517 ROE percentage points relative to linear persistence. Eight asset-scaled accounting ratios add a further 0.051 points, or 0.49\%. This accounting increment comes from nonnegative-ROE observations, reverses among negative-ROE observations, and is not clearly distinguishable from zero in 2020. An overlapping public panel with different ROE and predictor definitions also shows a smaller gain from additional accounting information than from sign asymmetry. A near-zero equity denominator in one company-year contributes 11.08\% and 15.75\% of pooled absolute error for the primary and public augmented LAD models, respectively, although the incremental accounting gain survives excluding that security and refitting. The evidence documents asymmetric short-run profitability persistence and a modest, uneven predictive contribution from the specified accounting ratios.
\end{abstract}

\clearpage
\section{Introduction}
The persistence of profitability is a longstanding economic question. How much of a firm's current performance carries into the next year, and what additional information helps distinguish persistent differences from temporary departures? The industrial-organization literature studies the durability of profit differences across firms and markets \citep{mueller1986,geroski1988}. Financial statements provide a natural source of evidence, but an accounting return can change because profits change, because its capital denominator changes, or both. Understanding that distinction matters when forming expectations about firm performance.

We examine short-run profitability persistence in Chinese firms and the information supplied by accounting ratios beyond current profitability. The outcome is next-year return on book equity (ROE). Our empirical comparison allows persistence to differ above and below zero, then asks whether eight asset-scaled accounting signals improve forecasts. It addresses the conditional predictability of accounting profitability; it does not identify the competitive forces or economic rents underlying persistent profit differences.

The forecasting literature supplies established benchmarks. \citet{fama2000} study profitability and earnings dynamics, while cross-sectional earnings forecasts enter valuation and implied-cost-of-capital applications \citep{hou2012,li2014}. The earnings-persistence specification in \citet{li2014} includes a loss indicator and its interaction with earnings. We adapt that form to ROE. A ratio's association with future profitability need not imply an improvement beyond such a persistence benchmark \citep{shmueli2010}.

\citet{tian2021} compare median regression with ordinary least squares (OLS) in profitability forecasting and connect their relative performance to tail heaviness and asymmetry; their specification also allows persistence to differ around a training-sample-median threshold. \citet{jackson2022} presents Chinese evidence on ROE mean reversion, and \citet{yu2024} compares robust methods for Chinese earnings forecasts. Our contribution is the empirical comparison in these historical panels: how much accuracy improves with zero-threshold persistence asymmetry, how much the specified accounting variables add, and how those increments vary across profitability states and equity-denominator conditions. Least absolute deviations (LAD) is used as an established conditional-median method.

The primary source is the accounting workbook underlying \citet{jiang2022}, reanalyzed with explicit variable definitions and expanding estimation windows. A public Wind-origin deposit \citep{peng2022} supplies a complementary comparison using sales margins and growth rates. The sources overlap in companies and years but use different ROE definitions and predictor sets. Within each panel, competing models share their observations and chronological training windows.

The main result is asymmetric persistence with a modest additional accounting contribution. In the primary persistence-first comparison, sign asymmetry reduces LAD mean absolute error (MAE) by 0.517 percentage points, followed by 0.051 points from the eight ratios. The accounting increment occurs among nonnegative-ROE observations and reverses among negative-ROE observations. Reversing the order of entry still gives a larger increment to asymmetry. The public panel shows the same ordering of overall gains. An annual-report reconstruction also explains how a small average-equity denominator concentrates both absolute and squared forecast errors in one company-year.

\section{Data and measurement}
\subsection{The accounting panel}
The supplied accounting workbook contains 34,799 security-year records for 2010--2020 and 4,445 security codes. Its source is identified as CSMAR in the accompanying thesis \citep{jiang2022}. We analyze the underlying records using explicit accounting definitions and chronological forecast evaluation. We retain the source observations and reconstruct accounting variables from their components.

Our population consists of observations with a known nonfinancial industry at the forecast origin in the supplied classification. The four excluded labels are capital market services, insurance, monetary financial services, and other financial industries. Of the original records, 1,495 lack an industry and 731 belong to these financial categories, leaving 32,573 potential origin records. Exact code-and-calendar-year joins produce 28,439 adjacent-year pairs; requiring finite current and next-year ROE leaves 28,035 pairs. The main evaluation comprises 15,258 forecasts for target years 2015--2019; 3,632 forecasts for 2020 form a separate final-year evaluation. Table~\ref{tab:sample} reports the annual composition.

The primary source is a retrospective listed-company export that includes prelisting fiscal histories. A deposited listing-date reference classifies 13,637 main-window origins as in or after the recorded listing year, 161 as one calendar year before it, and 1,460 as unmatched; all remain in the primary sample. A security code is the panel and resampling identifier. There are no duplicate code-year records. A check of year, total assets, net profit, operating profit, and share capital finds no duplicated accounting profiles among records with observed ROE. Company names are not used to merge records because some names refer to different codes with distinct financial histories.

We express ROE in percentage points by multiplying the workbook's decimal ratio by 100. Targeted annual-report checks for Vanke, Ping An Bank, and Zhongyin Cashmere in 2019 reproduce the supplied ratio as consolidated net profit divided by average beginning- and end-of-year consolidated equity. These checks establish the interpretation for the audited observations; they do not validate every source record. The main analysis retains all finite ROE observations, including negative and extreme values.

The eight additional predictors represent liquidity, contributed capital, operating performance, financing expense, net profitability, nonoperating income, taxation, and depreciation. Each is scaled by positive total assets (Table~\ref{tab:variables}). The workbook field labeled \texttt{liabilities} is current liabilities. Its \texttt{net\_assets} field is calculated as current assets less current liabilities and therefore measures working capital. We compute working capital from the two reported components so that absent inputs remain missing. We use income-statement finance expense and net nonoperating income scaled by assets, avoiding expense-denominator ratios whose interpretation changes when the denominator approaches zero.

\begin{table}[htbp]
\centering\small
\caption{Additional accounting signals in the primary panel}\label{tab:variables}
\begin{tabular}{p{.28\linewidth}p{.63\linewidth}}
\toprule
Signal & Numerator, divided by total assets \\
\midrule
Working capital & Current assets less current liabilities \\
Share capital & Reported share capital \\
Operating profit & Reported operating profit \\
Finance expense & Income-statement finance expense \\
Net profit & Consolidated net profit \\
Net nonoperating income & Nonoperating income less nonoperating expense \\
Income tax & Income tax expense \\
Depreciation & Depreciation of fixed assets \\
\bottomrule
\end{tabular}
\caption*{All inputs refer to the forecast-origin year. Nonpositive or missing total assets produce a missing signal; missing components are not replaced by accounting zeros. Missing-value processing uses only the training sample.}
\end{table}

\begin{figure}[htbp]
\centering
\includegraphics[width=\linewidth]{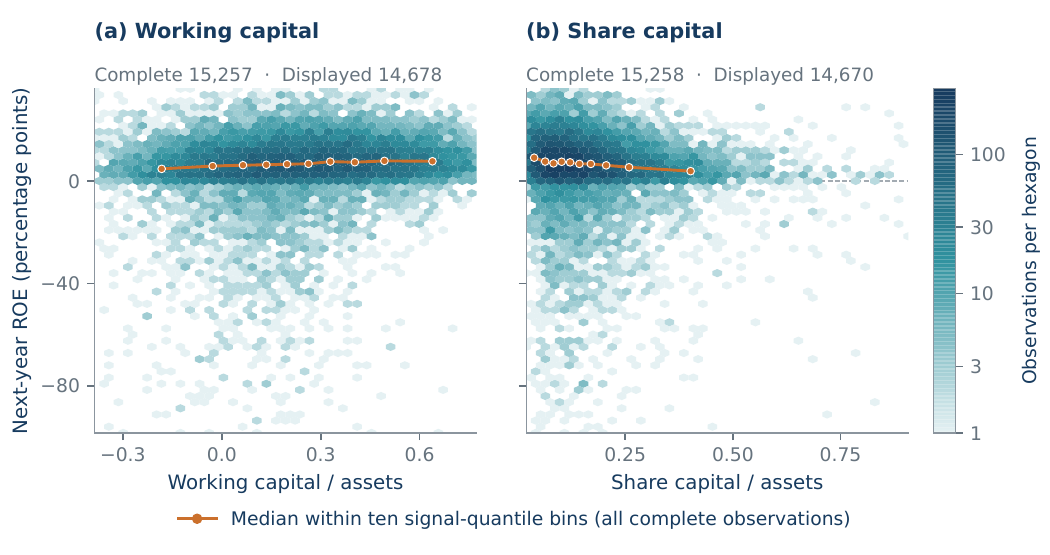}
\caption{Accounting signals and next-year profitability. Hexagons show counts of complete observations from the accounting panel, target years 2015--2019, on a logarithmic color scale. Each axis displays its 1st--99th percentile range; panel labels report complete and displayed observations. The connected points are median next-year ROE within ten equal-frequency signal bins, calculated before restricting the display. These are descriptive summaries, without regression fits or confidence bands. Ratios are expressed as fractions of assets; ROE is in percentage points. Display limits do not alter any forecast or error calculation.}\label{fig:relationships}
\end{figure}

Figure~\ref{fig:relationships} displays the marginal relationships of working capital and share capital with next-year ROE in the main evaluation sample. These descriptive plots use the signal definitions in Table~\ref{tab:variables}; incremental forecast value is evaluated by the model comparisons below.

\subsection{The public profitability panel}
The complementary panel is version 2 of the dataset deposited by \citet{peng2022}, distributed under CC BY 4.0 and described by its depositor as originating from Wind. The workbook contains 3,270 stocks and annual observations for 2009--2020. We use the worksheet containing all companies, including financial firms, and exclude rows preceding the recorded listing year. This leaves 30,100 security-year observations and 26,830 adjacent-year pairs. The 2015--2019 evaluation contains 13,970 forecasts; the 2020 evaluation contains 3,270.

Additional predictors are the deposited sales-margin, revenue-growth, and profit-growth fields. We retain the depositor's terminology where a fuller variable codebook is unavailable. Six annual-report checks for Vanke, Ping An Bank, and Zhongyin Cashmere in 2018--2019 reproduce this panel's ROE as parent-attributable net profit divided by average parent-attributable equity. This differs from the consolidated-equity measure in the accounting panel and from the officially reported weighted-average ROE. Both panels report percentages, but their target variables are not interchangeable.

Both sources lack announcement dates and restatement vintages, and supplied industry labels are not reconstructed at historical publication dates. All 3,270 public-panel securities have a recorded 2020 observation, with no observed exits and no recorded listings after 2018. This end-period-observed cohort is subject to potential survivorship bias; the deposit does not verify historical delisting coverage or legal survival status. Evaluation measures chronological predictability within these snapshots, rather than performance using information available on a particular trading date.

\section{Forecast design}
\subsection{Common benchmarks and accounting augmentation}
Let $r_{it}$ denote current ROE in percentage points and $y_{i,t+1}$ next-year ROE. The linear persistence specification is
\begin{equation}
 m_L(r_{it})=\alpha+\beta\widetilde r_{it},
\end{equation}
where the tilde denotes clipping at training-sample thresholds. The sign-asymmetric specification is
\begin{equation}
 m_A(r_{it})=\alpha+\beta\widetilde r_{it}
       +\gamma d_{it}+\delta d_{it}\widetilde r_{it},
 \qquad d_{it}=\mathbf{1}\{r_{it}<0\}.
\end{equation}
It permits different intercepts and slopes on either side of zero. Negative ROE is a sign category, not necessarily an accounting loss: negative equity can reverse the ratio's sign. The augmented specification adds the vector of accounting signals $z_{it}$ and its eligible missing-value indicators $q_{it}$:
\begin{equation}
 m_X(r_{it},z_{it})=m_A(r_{it})+\theta'\widetilde z_{it}+\eta'q_{it}.
\end{equation}
The same specification sequence is used for the three signals in the public panel. A post-analysis comparison reverses entry order by adding the same signals to linear LAD before adding sign asymmetry; all forecasts use the same rows and training rules.

OLS minimizes squared training errors and estimates a linear approximation to the conditional mean. LAD minimizes absolute training errors and estimates a linear approximation to the conditional median. These targets can differ when the conditional outcome distribution is asymmetric. We report both mean absolute error (MAE) and root mean squared error (RMSE), with MAE as the primary criterion. The principal contrast is the change in MAE from the sign-asymmetric LAD model to its accounting-augmented counterpart. This compares incremental information with the estimator and baseline held fixed. Historical training-target means and medians and the raw current-ROE forecast provide additional reference points.

\subsection{Training and evaluation}
For target year $T$, estimation uses every eligible pair whose target year is strictly earlier than $T$. The accounting panel starts with 2010 origins and 2011 targets; the public panel starts with 2009 origins and 2010 targets. Each year from 2015 through 2020 receives newly fitted models. Models within a panel use identical training and evaluation rows. We do not impute current or future ROE and do not delete large target values.

For each continuous predictor, the 1st and 99th percentiles of observed training values define clipping bounds. Missing accounting signals are replaced by the observed training median and receive a missing indicator if that indicator varies in training. Columns are standardized using training means and standard deviations. Constant and linearly dependent columns are removed deterministically. Transformations are then applied unchanged to the year's evaluation data. The negative-ROE indicator uses the original sign and its interaction uses clipped current ROE. Test outcomes never determine transformations or estimation. LAD is solved as a linear program; OLS uses least squares. There is no outcome-driven feature selection or hyperparameter search within an evaluation year.

The 2015--2019 main window separates the main comparison from the unusual final year, 2020, while retaining several annual forecast cohorts. The study was conducted in October 2026 and is retrospective, without preregistration. The public-panel analysis preceded the recovered-workbook analysis. The thesis motivated its ratios using prior literature and data availability, then compared specifications using in-sample results. We fixed the reformulated signals before this study's forecast comparisons, but their development used the same historical period. The calendar split separates estimation and evaluation observations; it is not a prospective research design.

\subsection{Loss differences and uncertainty}
For $N$ evaluation observations, define
\begin{equation}
\operatorname{MAE}_k=N^{-1}\sum_{it}|y_{i,t+1}-\widehat y_{i,t+1,k}|,
\quad
\operatorname{RMSE}_k=\left[N^{-1}\sum_{it}(y_{i,t+1}-\widehat y_{i,t+1,k})^2\right]^{1/2}.
\end{equation}
For benchmark $b$ and augmented model $a$, the absolute MAE gain is $\Delta=\operatorname{MAE}_b-\operatorname{MAE}_a$ and the relative gain is $100\Delta/\operatorname{MAE}_b$. Positive values favor augmentation. Percentage-point losses and percentage reductions are reported separately. We report annual results alongside pooled losses because financial forecast errors can share calendar shocks. We also inspect negative- and nonnegative-origin ROE groups and a security-balanced MAE that gives each security's average error equal weight.

Paired security-cluster resampling preserves each selected security's entire evaluation history and both models' errors. We use 2,000 bootstrap draws with seed 20261025 and percentile 95\% intervals. Clustering follows the dependence concerns in financial panels emphasized by \citet{petersen2009,cameron2015}. These intervals condition on fitted forecasts and realized calendar years: they quantify variation across sampled security histories, without refitting models or estimating uncertainty across future macroeconomic regimes. Annual comparisons supply the complementary evidence about stability over the observed years.

Sensitivity analyses add the same industry controls to the fitted specifications in the accounting panel and refit after excluding the security responsible for the largest observed squared error. The latter is an influence analysis, not the primary sample definition. An additional comparison retains the literal eight algebraic ratios in the supplied code, with their definitions stated in the appendix. A post-analysis diagnostic also clips the current-ROE forecast at the same training thresholds, separating the fitted-model comparison from the effect of predictor clipping. These checks ask whether the incremental comparison depends on industry composition, a single extreme case, or the accounting representation.

\section{Results}
\subsection{Persistence shape contributes more than additional ratios}
Table~\ref{tab:main} reports forecasts for the main 2015--2019 window. In the accounting panel, the historical-median forecast has MAE 12.297 percentage points and the raw current-ROE forecast has MAE 12.613. A diagnostic that clips current ROE using the same training thresholds improves the persistence forecast to 11.453. Linear LAD reduces MAE to 10.917. Allowing different persistence above and below zero lowers it further to 10.401, a reduction of 0.517 percentage points, or 4.73\%. The paired security-cluster 95\% interval for that absolute reduction is 0.448--0.584 points.

\begin{figure}[htbp]
\centering
\includegraphics[width=\linewidth]{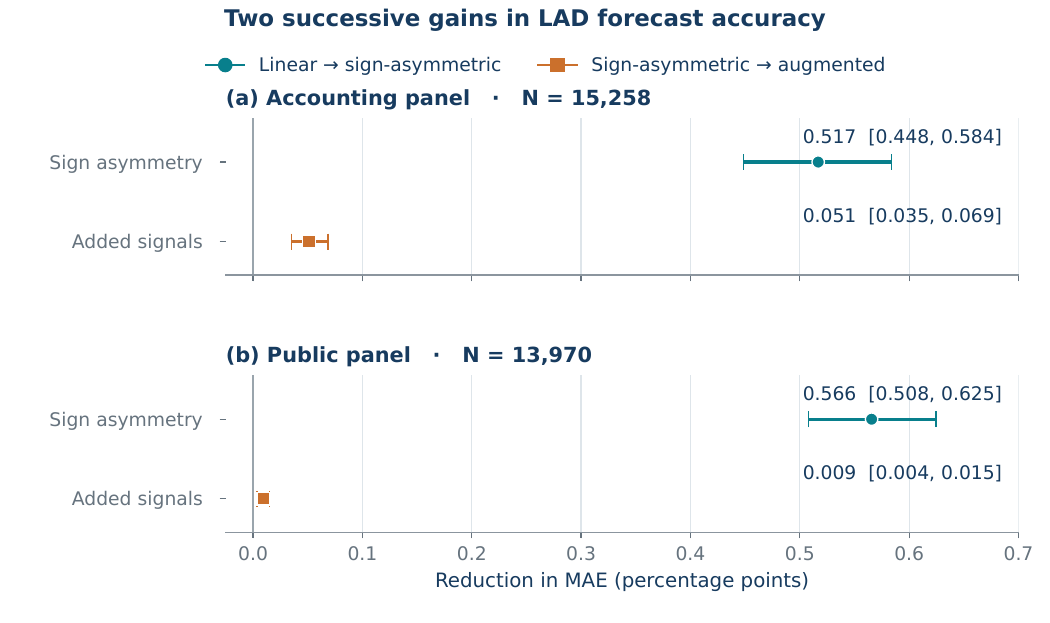}
\caption{Two successive improvements in LAD forecast accuracy, with persistence entering first. Sign asymmetry compares the asymmetric specification with linear persistence; accounting signals compare the augmented specification with asymmetric persistence. Points show pooled 2015--2019 MAE reductions and bars show conditional 95\% paired security-cluster bootstrap intervals. Panels use their respective samples, targets, and predictor sets.}\label{fig:gains}
\end{figure}

Adding the eight accounting signals reduces MAE from 10.401 to 10.350. The 0.0511-point gain corresponds to a 0.491\% reduction, with a conditional 95\% interval of 0.0352--0.0686 points. The gain is measured precisely across the sampled security histories but is small relative to total error and to the gain from sign asymmetry. Figure~\ref{fig:gains} places the two nested improvements on the same scale. This persistence-first comparison measures accounting information beyond the sign-asymmetric benchmark. Reversing the order, accounting signals improve linear LAD by 0.108 points and sign asymmetry then adds 0.459 points. Thus the increments depend on the benchmark, while the larger asymmetry increment persists in both orders. Security-balanced MAE falls from 11.017 for linear LAD to 10.569 for asymmetric LAD and 10.513 with accounting signals.

\begin{table}[htbp]
\centering\small
\caption{Forecast accuracy, target years 2015--2019}\label{tab:main}
\begin{tabular}{lrrrr}
\toprule
 & \multicolumn{2}{c}{Accounting panel} & \multicolumn{2}{c}{Public panel}\\
\cmidrule(lr){2-3}\cmidrule(lr){4-5}
Model & MAE & RMSE & MAE & RMSE\\
\midrule
Historical mean & 12.464 & 164.698 & 9.166 & 135.882\\
Historical median & 12.297 & 164.748 & 9.159 & 135.883\\
Current ROE & 12.613 & 162.999 & 8.900 & 131.202\\
OLS: linear & 11.457 & 164.049 & 7.808 & 135.563\\
OLS: sign-asymmetric & 11.485 & 164.073 & 7.471 & 135.656\\
OLS: plus accounting signals & 11.628 & 163.966 & 7.517 & 135.609\\
LAD: linear & 10.917 & 164.174 & 7.767 & 135.532\\
LAD: sign-asymmetric & 10.401 & 164.586 & 7.202 & 135.732\\
LAD: plus accounting signals & 10.350 & 164.565 & 7.192 & 135.726\\
\bottomrule
\end{tabular}
\caption*{Errors are percentage points of ROE. Each panel has common rows across models: 15,258 forecasts and 3,542 securities in the accounting panel; 13,970 forecasts and 3,270 securities in the public panel. The panels differ in population, ROE definition, and accounting predictors. Models are fitted only on earlier target years. The current-ROE benchmark uses the unmodified origin value.}
\end{table}

The estimator comparison reinforces the importance of the objective being forecast. With the eight accounting signals, LAD has MAE 10.350, compared with 11.628 for OLS, an 11.0\% reduction. Within OLS, adding accounting signals instead increases MAE from 11.485 to 11.628. Under RMSE, however, OLS with signals scores 163.966 against 164.565 for LAD with signals. A model fitted to squared errors can outperform on that criterion while giving worse absolute-error forecasts. The ranking depends on the forecasting objective, consistent with the established mean-versus-median comparison in profitability forecasting \citep{tian2021}.

\subsection{The small accounting gain is uneven across firms and years}
The main-window accounting gain is positive in all five annual LAD comparisons, ranging from 0.032 to 0.065 percentage points (Table~\ref{tab:annual}). Table~\ref{tab:contrasts} separates observations by the sign of origin-year ROE. For the 13,738 nonnegative-origin observations, accounting augmentation reduces MAE from 6.299 to 6.234, a gain of 0.0646 points. For the 1,520 negative-origin observations, MAE instead rises from 47.471 to 47.542. Thus the pooled improvement does not indicate better prediction of the negative-ROE group.

Sign asymmetry itself has a different pattern. Relative to linear LAD, it reduces MAE by 4.239 points among negative-origin observations and by 0.105 points among nonnegative-origin observations. Across the five estimation windows, the asymmetric LAD slope is 0.773--0.785 for nonnegative ROE but $-0.061$ to $-0.056$ for negative ROE, within the clipping bounds. The negative group has a median current ROE of $-12.705\%$ but a median next-year ROE of $1.652\%$; 30.4\% remain negative in the following year. Its mean next-year ROE, by contrast, is $-33.858\%$. This large mean--median difference shows why extrapolating a common linear persistence relation and predicting the middle of the next-year distribution are distinct tasks.

\begin{figure}[htbp]
\centering
\includegraphics[width=\linewidth]{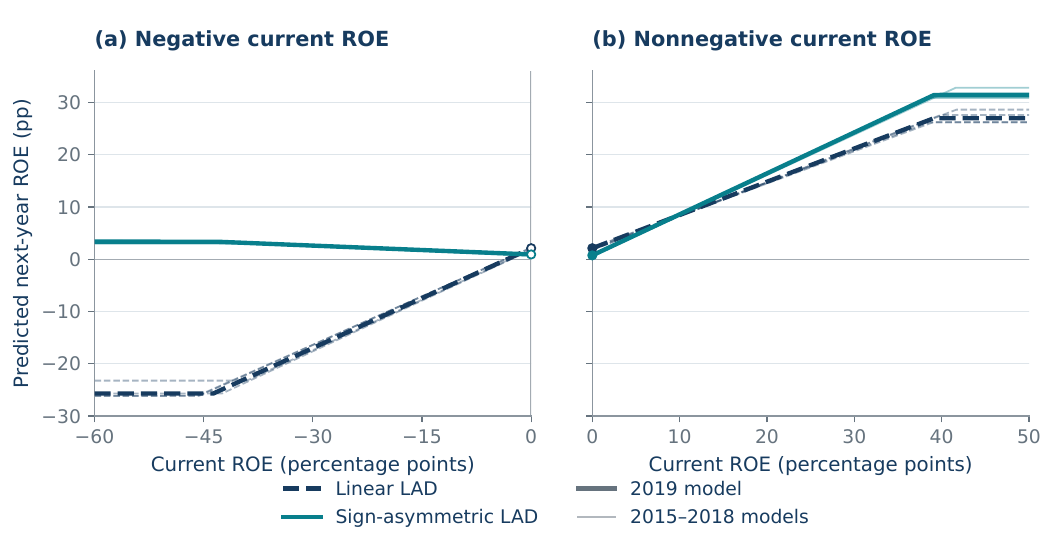}
\caption{Fitted LAD persistence functions in the accounting panel. Linear and sign-asymmetric forecasts are evaluated using the saved models for target years 2015--2019, including each model's original training-sample clipping thresholds. Bold curves show the 2019 model and thin curves the four earlier models; their spread is not a confidence interval. Negative and nonnegative origins are shown separately, preserving the asymmetric model's possible jump at zero. Both panels have the same vertical scale. Neither model in this figure includes the additional accounting signals.}\label{fig:persistence}
\end{figure}

Figure~\ref{fig:persistence} makes the fitted persistence contrast visible: the negative-ROE branch is nearly flat, whereas positive current ROE carries substantially more persistence. The curves also show where training-sample clipping makes forecasts constant in current ROE.

\begin{table}[htbp]
\centering\small
\caption{Incremental accounting gains in the primary panel}\label{tab:contrasts}
\begin{tabular}{lrrrr}
\toprule
Evaluation group & $N$ & Gain (pp) & 95\% interval (pp) & Gain (\%)\\
\midrule
2015--2019, all & 15,258 & 0.0511 & [0.0352, 0.0686] & 0.491\\
Negative origin ROE & 1,520 & -0.0713 & [-0.1355, -0.0031] & -0.150\\
Nonnegative origin ROE & 13,738 & 0.0646 & [0.0486, 0.0811] & 1.026\\
2020, all & 3,632 & 0.0198 & [-0.0078, 0.0481] & 0.205\\
\bottomrule
\end{tabular}
\caption*{Positive gains favor the augmented LAD model. Sign groups refer to current ROE and the 2015--2019 evaluation. Intervals use 2,000 paired security-cluster draws of fixed forecast errors, conditional on realized calendar years. They are descriptive intervals for the reported contrasts, without multiplicity adjustment.}
\end{table}

For 2020, sign asymmetry again improves on linear LAD, reducing MAE by 0.682 points. The added accounting gain is only 0.0198 points, with a 95\% interval from $-0.0078$ to 0.0481. The final-year evidence therefore does not establish a further accounting improvement.

\begin{figure}[htbp]
\centering
\includegraphics[width=\linewidth]{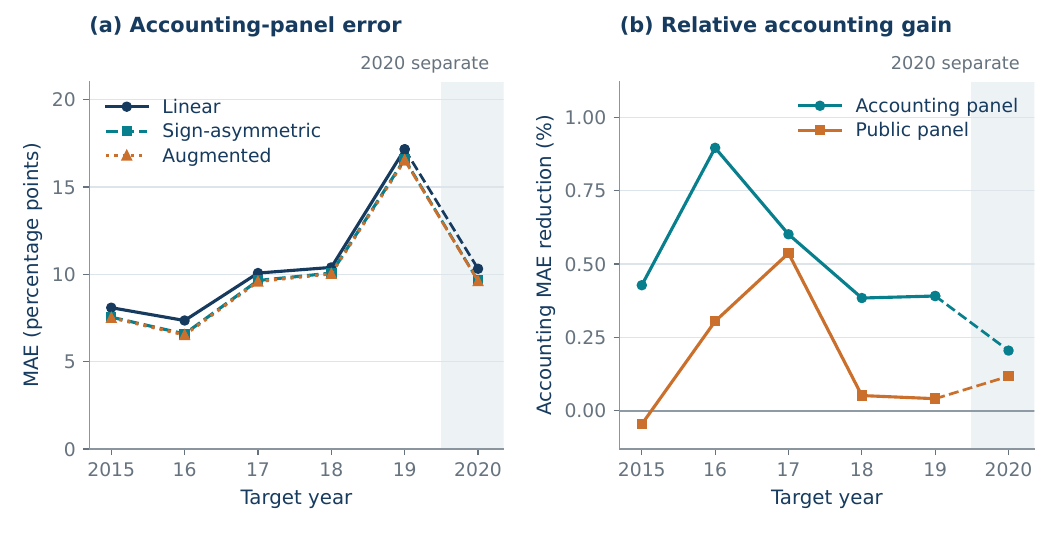}
\caption{Forecast performance across target years. The left panel reports accounting-panel MAE for the three LAD specifications. The right panel reports the percentage reduction in MAE when accounting signals are added to sign-asymmetric LAD, separately for the accounting and public panels. Positive values favor the added signals. Points reproduce the annual estimates in Table~\ref{tab:annual}; connecting lines guide the eye and are not fitted trends. The shaded 2020 evaluation uses models re-estimated on earlier target years. Its connection to 2019 is dashed to distinguish it from the main window. The two source panels have different targets and predictor sets. Section~\ref{sec:tails} reports the contribution of Zhongyin Cashmere to the 2019 spike.}\label{fig:annual}
\end{figure}

Figure~\ref{fig:annual} shows the annual forecast-error levels and the relative accounting gains reported in Table~\ref{tab:annual}. The separate 2020 evaluation is shaded.

\subsection{Complementary evidence from margins and growth}
In the public panel, linear LAD has MAE 7.767 percentage points, sign-asymmetric LAD 7.202, and LAD with margins and growth rates 7.192 (Table~\ref{tab:main}). Sign asymmetry reduces MAE by 0.566 points, or 7.28\%, whereas the three additional signals reduce it by 0.00945 points, or 0.131\%. The latter conditional 95\% interval is 0.00369--0.01527 points. The annual increment is negative in 2015 and positive in 2016--2019; the relative gains are below 0.6\% in every year. Reversing the entry order, the public signals improve linear LAD by 0.116 points and sign asymmetry then adds 0.459 points. Security-balanced MAE is 7.216, 6.732 and 6.721 for linear, asymmetric and augmented LAD, respectively. OLS augmentation slightly worsens MAE, from 7.471 to 7.517.

This panel supports the same ordering of improvements, despite different additional variables and a different accounting definition of ROE. The magnitudes should not be pooled across sources. In particular, the lower public-panel error cannot be attributed to its predictor set because its cohort and target definition also differ.

\subsection{Equity denominators and forecast-loss concentration}\label{sec:tails}
The accounting-panel LAD model with signals has MAE 10.350 but RMSE 164.565 percentage points. Zhongyin Cashmere in 2019 accounts for 11.08\% of its pooled absolute error, contributing 1.146 points to MAE, and 74.05\% of squared error. The public-panel shares are 15.75\% and 97.34\%, respectively. MAE is therefore materially affected as well as RMSE.

The same observation contributes 30.62\% of the primary augmented model's 2019 absolute error and explains much of the spike in Figure~\ref{fig:annual}. Removing only this company-year from scoring, with forecasts fixed, lowers 2019 MAE from 16.527 to 11.469; the latter still exceeds 2018's 10.029 and 2020's 9.613. Public-panel 2019 MAE falls from 11.678 to 6.840 under the same scoring deletion. These calculations are distinct from the whole-security exclusion and refit below.

The extreme value has an identifiable accounting origin. Zhongyin's 2019 consolidated net loss of CNY 2.732 billion is divided by average consolidated equity of only CNY 15.621 million, yielding ROE of approximately $-17{,}489.47\%$. The average equity is small because opening equity is negative and closing equity positive. The parent-attributable denominator used in the public panel is CNY 17.264 million, producing its different extreme ROE. Appendix C provides the reconstruction from the annual report.

Excluding this security from every training and evaluation window and refitting leaves the primary accounting gain almost unchanged: 0.0510 points, or 0.554\%, with a 95\% interval of 0.0342--0.0691 points. In the public panel, the corresponding gain remains 0.00931 points, or 0.155\%. The small incremental-accounting result therefore survives removing this particular extreme security, even though raw squared-error levels are highly sensitive to it. The alternative eight algebraic ratios also yield a small accounting-panel gain of 0.0487 points (0.468\%); the main result is not created by the revised representation of those signals.

Adding matched industry controls to both LAD specifications leaves an accounting gain of 0.0492 percentage points, or 0.471\%, with a conditional 95\% interval of 0.0331--0.0669 points (Table~\ref{tab:sensitivity}). Accounting augmentation thus yields a small increment with or without these controls.

\section{Discussion and conclusion}
Profitability persistence differs sharply across the sign of current ROE in the primary historical panel. The primary asymmetric LAD model produces nearly flat, modestly positive median-oriented forecasts following negative ROE, while substantially more of positive current ROE carries into its next-year forecast. Allowing this difference contributes more to pooled absolute-error accuracy than the specified additional accounting ratios in either entry order. This is evidence about short-run accounting-profitability dynamics, complementing the longer-run profit-persistence questions in industrial organization \citep{mueller1986,geroski1988}.

The accounting ratios supply a small further gain once persistence is modeled asymmetrically. In the primary pooled models, this gain occurs among nonnegative-ROE observations and does not extend clearly to the separate 2020 evaluation. Current ROE already summarizes several consequences of firms' operating and financing choices; the small incremental gain measures what the specified ratios contribute beyond that benchmark. It does not measure the total information in financial statements or the causal effect of changing any ratio.

The comparison between LAD and OLS follows established work on profitability forecasting under heavy tails and asymmetry \citep{tian2021,yu2024}. The additional accounting interpretation is consequential: a near-zero equity denominator produces an extreme realized ratio that materially affects MAE as well as RMSE. The persistence and accounting increments should therefore be read alongside their concentration and the actual exclusion refits. The decision value of the 0.49\% MAE gain remains unmeasured. Expectation-based valuation requires mean forecasts.

The observed reversals can reflect business recovery, temporary charges, nonrecurring income and reporting incentives. Shenzhen main/SME-board rules in 2018 linked consecutive audited net losses to delisting-risk warnings and subsequent suspension \citep{szse2018}, and earnings-threshold incentives have been studied in China \citep{jiangwang2008}. Such rules may contribute to the observed negative-ROE reversals, but these forecasts do not separate their effect from operating changes or cohort selection; boards and periods also had different rules.

The evidence concerns selected historical snapshots, a bounded signal family and fitted linear or sign-asymmetric relationships. In particular, the public cohort is observed through 2020 and does not establish coverage of firms that exited earlier; announcement and restatement vintages are unavailable. Fitted profitability persistence depends on the sign of current ROE, while the additional predictive content of these accounting ratios is modest and uneven. Generalization to later periods and the mechanisms underlying the transitions require further evidence.

\clearpage
{\footnotesize
\renewcommand{\baselinestretch}{1}\selectfont
\setlength{\bibsep}{2pt}
\bibliographystyle{plainnat}
\bibliography{refs}
}
\clearpage
\appendix
\section{Sample construction and implementation}
\begin{table}[htbp]
\centering\small
\caption{Eligible forecast pairs by target year}\label{tab:sample}
\begin{tabular}{lrrrr}
\toprule
 & \multicolumn{2}{c}{Accounting panel} & \multicolumn{2}{c}{Public panel}\\
\cmidrule(lr){2-3}\cmidrule(lr){4-5}
Target year & Pairs & Negative origin & Pairs & Negative origin\\
\midrule
2010 & -- & -- & 1,444 & 106\\
2011 & 2,019 & 104 & 1,768 & 59\\
2012 & 2,257 & 146 & 2,028 & 93\\
2013 & 2,405 & 220 & 2,174 & 164\\
2014 & 2,464 & 227 & 2,176 & 158\\
2015 & 2,580 & 254 & 2,294 & 171\\
2016 & 2,774 & 362 & 2,509 & 263\\
2017 & 3,051 & 246 & 2,732 & 165\\
2018 & 3,397 & 227 & 3,165 & 157\\
2019 & 3,456 & 431 & 3,270 & 310\\
2020 & 3,632 & 444 & 3,270 & 320\\
\bottomrule
\end{tabular}
\caption*{Each pair links the same security in consecutive calendar years. Main evaluation targets are 2015--2019; preceding targets enter initial training and 2020 is reported separately. Negative origin means current ROE below zero.}
\end{table}

The accounting panel defines eligibility using industry at the forecast origin. A company's next-year classification does not determine inclusion. Year-specific source labels can change over time, although their publication and revision dates are unavailable. Security histories are joined only across consecutive calendar years; a missing year is never bridged. The public panel retains the listing year and later years, removing prelisting observations from both training and evaluation.

The accounting-panel preprocessing requires positive finite total assets for every assets-scaled signal. Among the 28,035 eligible pairs, missing counts are 1 for working capital, 0 for share capital, 0 for operating profit, 1 for finance expense, 0 for net profit, 204 for net nonoperating income, 109 for tax, and 19 for depreciation. Required current and next-year ROE are always observed. The public panel's three additional predictors are numerically observed on its eligible pairs; the deposit provides no separate missing-value flags.

Standardization occurs after clipping and training-median imputation. Missing indicators that are constant in training are omitted. Any remaining rank dependence is removed in listed column order using an incremental matrix-rank tolerance of $10^{-9}$. Industry controls use categories observed in training, with the alphabetically first as the reference. Unseen evaluation categories map to that reference. These controls are applied identically to competing fitted models. LAD minimizes the sum of nonnegative absolute-deviation variables under the corresponding linear equality constraints, using SciPy's HiGHS linear-programming solver.

\begin{figure}[htbp]
\centering
\includegraphics[width=\linewidth]{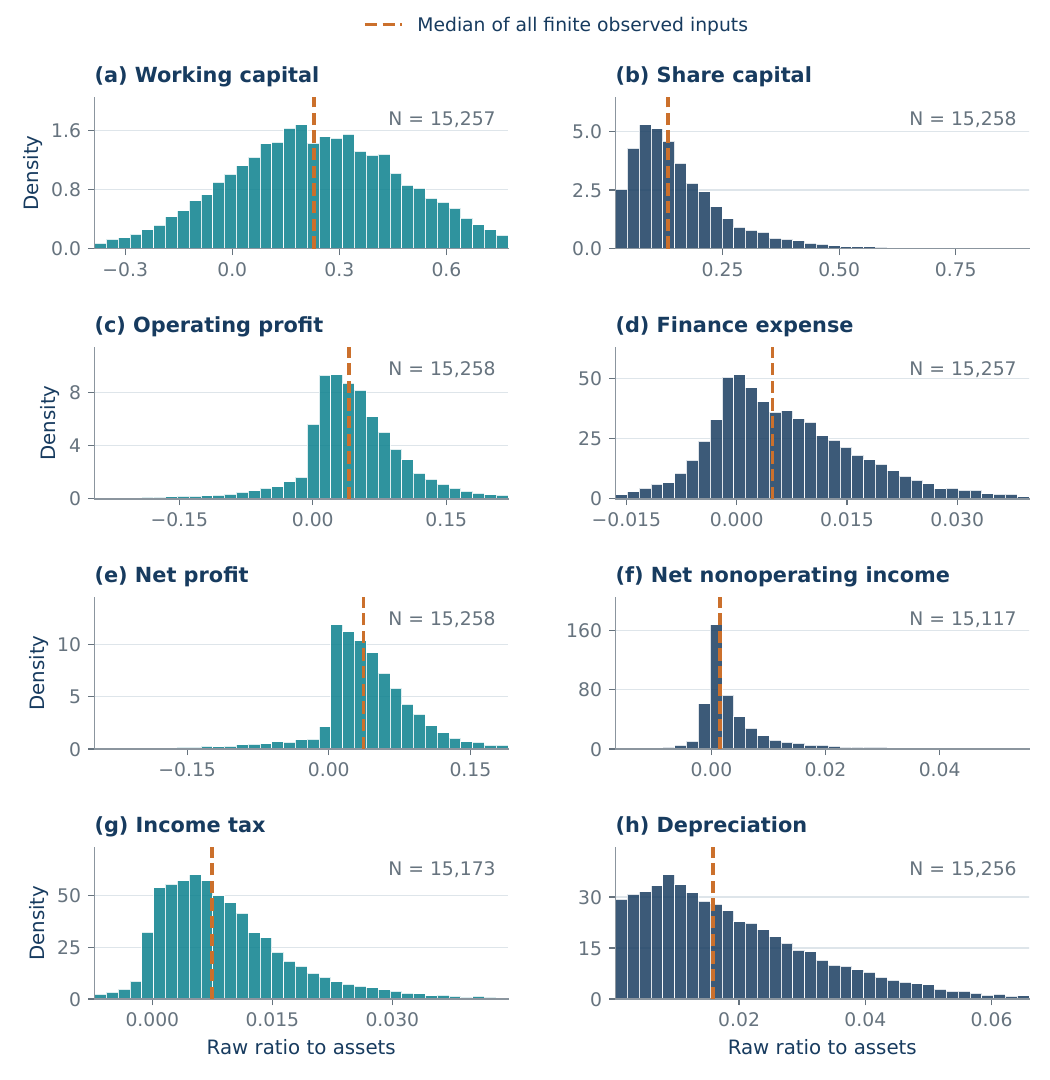}
\caption{Distributions of the eight accounting signals, accounting panel, target years 2015--2019. Each histogram displays the 1st--99th percentile range of that signal's observed finite values; the other observations remain in estimation and evaluation. Density is count divided by bin width and the full number of observed values, so the visible bars are not renormalized after limiting the display. Dashed lines mark medians. Panel labels give the observed sample sizes. Horizontal units are fractions of total assets and differ in range across panels. These raw-input summaries do not show the year-specific training transformations used by the models.}\label{fig:distributions}
\end{figure}

Figure~\ref{fig:distributions} describes the marginal distributions of the eight accounting signals in the main evaluation sample. Each panel uses its observed finite values, before model clipping or missing-value imputation.

\section{An alternative representation of accounting signals}
The accompanying code for the earlier thesis uses eight algebraic signals. For a transparent comparison, the alternative model retains their formulas: $(CA-CL)/A$, $(CA-CL-SC)/A$, $(OP-FE)/A$, $NOI/NOE$, $NP/A$, $EBIT/FE_{CF}$, $TAX/A$, and $DEP/A$. Here $A$ is total assets; $CA$ and $CL$ are current assets and current liabilities; $SC$ is share capital; $OP$ is operating profit; $FE$ is income-statement finance expense; $NOI$ and $NOE$ are nonoperating income and expense; $NP$ is net profit; $FE_{CF}$ is the finance-expense adjustment in the cash-flow reconciliation; and $TAX$ and $DEP$ are tax expense and depreciation. These quantities are treated as algebraic predictors. In particular, $(CA-CL-SC)/A$ is not retained earnings and $EBIT/FE_{CF}$ is not interest coverage. Exactly zero or missing expense denominators produce missing signals. Division of the fourth and sixth ratios by one million in the supplied script has no effect after standardization and is omitted. This sensitivity uses the same observations, preprocessing, and expanding windows as the main comparison.

\section{ROE construction and a small-equity denominator}
Table~\ref{tab:roecheck} reports targeted primary-source checks using the companies' 2019 annual reports \citep{vanke2019annual,pinganbank2019annual,zhongyin2019annual}. The accounting panel's consolidated ratio and the public panel's parent-attributable ratio answer different accounting questions. Even when both are computed correctly, they need not equal one another or the report's weighted-average measure.

\begin{table}[htbp]
\centering\small
\caption{Reconstructed 2019 ROE and its equity denominator}\label{tab:roecheck}
\begin{tabular}{lrrrr}
\toprule
 & \multicolumn{2}{c}{Consolidated accounts} & \multicolumn{2}{c}{Parent-attributable accounts}\\
\cmidrule(lr){2-3}\cmidrule(lr){4-5}
Company & Average equity & ROE (\%) & Average equity & ROE (\%)\\
\midrule
Vanke &253,099.923 &21.7825 &171,911.312 &22.6117\\
Ping An Bank &276,512.500 &10.1966 &276,512.500 &10.1966\\
Zhongyin Cashmere &15.621 &$-17,489.4720$ &17.264 &$-15,824.4158$\\
\bottomrule
\end{tabular}
\caption*{Average equity is the arithmetic mean of beginning- and end-of-year book equity, in CNY million. ROE equals the corresponding net profit divided by average equity, multiplied by 100. Reconstructed consolidated ROE agrees with the supplied decimal ratios within $4.9\times10^{-7}$ before conversion to percentages. The public-panel ratios agree to their reported four decimal places. The public-panel check also covers 2018.}
\end{table}

For Zhongyin Cashmere in 2019, consolidated net profit was CNY $-2{,}731.991$ million. Beginning consolidated equity was CNY $-1{,}069.720$ million and ending equity CNY $1{,}100.962$ million, yielding average equity of only CNY 15.621 million. A large negative ROE therefore follows from the reported accounting quantities without a decimal-point error. Parent-attributable opening equity differs slightly, producing the public panel's different ratio. This example explains why raw squared forecast errors can be dominated by an observation whose denominator crosses zero.

\clearpage
\section{Annual and sensitivity results}
\begin{table}[htbp]
\centering\small
\caption{Annual LAD forecast errors and incremental accounting gains}\label{tab:annual}
\begin{tabular}{lrrrrrr}
\toprule
 & \multicolumn{4}{c}{Accounting panel} & \multicolumn{2}{c}{Public panel}\\
\cmidrule(lr){2-5}\cmidrule(lr){6-7}
Year & Linear & Asymmetric & Augmented & Gain (\%) & Augmented & Gain (\%)\\
\midrule
2015 & 8.087 & 7.544 & 7.511 & 0.428 & 6.141 & -0.046\\
2016 & 7.353 & 6.586 & 6.527 & 0.896 & 4.814 & 0.305\\
2017 & 10.070 & 9.642 & 9.584 & 0.601 & 5.029 & 0.537\\
2018 & 10.393 & 10.068 & 10.029 & 0.384 & 7.073 & 0.052\\
2019 & 17.155 & 16.592 & 16.527 & 0.391 & 11.678 & 0.041\\
\midrule
2020 & 10.315 & 9.633 & 9.613 & 0.205 & 7.445 & 0.118\\
\bottomrule
\end{tabular}
\caption*{Model columns report MAE in percentage points. Gain is the percentage reduction in MAE from sign-asymmetric to accounting-augmented LAD. The separate 2020 row uses a model re-estimated on targets through 2019.}
\end{table}

\begin{table}[htbp]
\centering\small
\caption{Sensitivity of the 2015--2019 incremental accounting comparison}\label{tab:sensitivity}
\begin{tabular}{lrrrr}
\toprule
Specification & $N$ & Baseline MAE & Augmented MAE & Gain (\%)\\
\midrule
Primary & 15,258 & 10.401 & 10.350 & 0.491\\
With industry controls & 15,258 & 10.430 & 10.381 & 0.471\\
Exclude 000982 and refit & 15,253 & 9.206 & 9.155 & 0.554\\
Alternative eight ratios & 15,258 & 10.401 & 10.352 & 0.468\\
\bottomrule
\end{tabular}
\caption*{Baseline is sign-asymmetric LAD; augmented adds the relevant accounting signals. Industry controls enter both models identically. Exclusion removes the security from every training and evaluation window before preprocessing. The alternative signal formulas are stated in Appendix B. Errors are percentage points.}
\end{table}

\section{Data and code availability}
Analysis code, pinned dependencies, source checksums, aggregate results, and the data and code for all five figures are available in the \href{https://github.com/williamguey/profitability-persistence-china}{public GitHub repository}. The figures can be rebuilt offline from the included aggregates. Full public-panel estimation starts from the deposited source \citep{peng2022}, available under CC BY 4.0. Exact primary-panel re-estimation requires authorized access to the author-held CSMAR-derived workbook; it is not redistributed. Company annual reports used for the measurement checks are linked in the bibliography.

\end{document}